\documentclass[prx,nofootinbib,superscriptaddress,twocolumn,longbibliography]{revtex4-2}
\usepackage{amsmath,amssymb,mathtools}
\usepackage{bbold}
\usepackage{graphicx}
\usepackage{multirow}
\usepackage[colorlinks=true,linkcolor=blue,citecolor=blue,urlcolor=blue]{hyperref}

\newcommand{\G}{\mathcal{G}}
\newcommand{\bL}{\mathbf{L}}
\newcommand{\bZ}{\mathbf{Z}}
\newcommand{\id}{\mathbb{1}}
\newcommand{\Wo}{\mathbb{W}_\text{odd}}
\newcommand{\We}{\mathbb{W}_\text{even}}
\newcommand{\W}{\mathbb{W}}
\newcommand{\Wt}{\tilde{\mathbb{W}}}
\newcommand{\Sw}{\mathbb{T}}
\newcommand{\Swt}{\tilde{\mathbb{T}}}
\newcommand{\defeq}{\mathrel{\coloneqq}}

\begin{document}
\title{Matrix Product Operator Intertwiners for Stochastic Circuits}

\author{Jimin Li}
\email{jl939physics@gmail.com}
\affiliation{Centre for Quantum Information and Foundations, Department of Applied Mathematics and Theoretical Physics,
University of Cambridge, Wilberforce Road, Cambridge CB3 0WA, United Kingdom}

\author{Frank Verstraete}
\affiliation{Centre for Quantum Information and Foundations, Department of Applied Mathematics and Theoretical Physics, University of Cambridge, Wilberforce Road, Cambridge CB3 0WA, United Kingdom}
\affiliation{Department of Physics and Astronomy, Ghent University, Krijgslaan 281, S9, B-9000 Ghent, Belgium}

\begin{abstract}
Duality transformations are widely found in equilibrium and out-of-equilibrium statistical mechanical systems, and the latter typically show richer complexity. In this work, we consider dualities in driven stochastic circuits and their implementation by matrix product operators (MPOs). Specifically, we generalise the zipper condition of matrix product states to operators and apply it to discrete-time dynamics. We consider the $SO(4)$ exclusion process with driven boundaries, and show that the generic out-of-equilibrium circuits are equivalent to equilibrium circuits via an MPO of bond dimension that grows polynomially with the system size. Furthermore, we apply the construction to the stochastic six-vertex model at its symmetric point, and establish the same duality.
\end{abstract}
\maketitle

\section{Introduction}
\begin{figure}[t]
\centering
\includegraphics[width=\columnwidth]{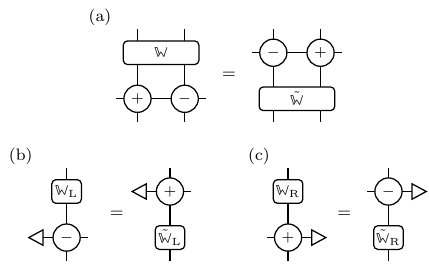}
\caption{Diagrammatic representation of the local relations. Circles labelled $\pm$ are the tensors $\mathbf L(\pm x)$, and triangles the boundary vectors $\langle w|$ and $|v\rangle$. Boxes are gates: a two-site box labelled $\mathbb W$ on sites $i$ and $i+1$ is the bulk gate $\mathbb W_{i,i+1}$, one-site boxes are the reservoir gates $\mathbb W_\text{L,R}$, and a tilde denotes the corresponding dual gate.}
\label{fig:local}
\end{figure}
\begin{figure*}[t]
\centering
\includegraphics{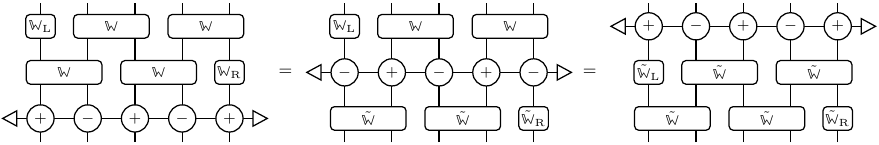}
\caption{One time step of the driven brickwork circuit passes through the staggered MPO, shown for $N=5$.}
\label{fig:brickwork}
\end{figure*}

Discrete-time dynamics such as circuits and transfer matrices describe large classes of physical systems~\cite{Baxter1982,BCP2026}. For quantum systems, they arise from the Trotterisation of Hamiltonian dynamics~\cite{VZP2018}. For out-of-equilibrium statistical mechanical systems, cellular automata with parallel or sequential update are standard models of traffic and transport~\cite{RSS1996,RSSS1998}, and their steady states can often be written as matrix product states~\cite{Hinrichsen1996,HoneckerPeschel1997,deGierNienhuis1999,ERS1999,WoelkiSchreckenberg2009,blythe2007nonequilibrium,TV2010}.

To understand the physical properties of many-body systems efficiently, duality transformations have been found and applied to reduce the complexity of the problem~\cite{KramersWannier1941,Savit1980}. For quantum spin chains and statistical mechanical models, they are implemented by matrix product operators (MPOs), which map the local terms of a Hamiltonian onto those of its dual term by term~\cite{aasen2016topological,LDOV2023,lootens2024dualities,CPSV2021,SCG2026}. Dualities have also been widely considered in out-of-equilibrium physics~\cite{liggett1985interacting,Schutz1997,giardina2009duality,BCS2014,frassek2020duality,GiardinaRedig2025}. Boundary-driven Markov processes are the simplest models of transport out of equilibrium~\cite{derrida1993exact,Derrida2007,deGierEssler2006}. For example, the system is coupled to reservoirs at different particle densities, and out-of-equilibrium steady states exhibit long-range correlations~\cite{Spohn1983}.

Out-of-equilibrium dualities can show novel structure, beyond the gauging procedure that is widely appreciated for quantum spin chains~\cite{Shao2023,Chen2025}. For example, a driven process can have a duality transformation that is implemented by the telescoping of local terms~\cite{FdGLV2026}. For circuits and transfer matrices, the dynamics is a product of gates rather than a sum of local terms, i.e., there is no sum in which local divergences could telescope.

In this work, we generalise the zipper condition of matrix product states to operators~\cite{HaegemanVerstraete2017,GMSV2026}, and show that it takes over the role of the telescoping sum. We formulate generalised exchange relations for gates, in which every gate passes through the MPO exactly and exchanges two shifted tensors, and the reservoir gates convert one shift into the other.

Specifically, we consider three circuits that are closely related to the symmetric simple exclusion process (SSEP) and we apply the matrix algebra developed in FdGLV~\cite{FdGLV2026}. We first consider the four-species exclusion process associated with the $D_2\cong\mathfrak{so}(4)$ algebra~\cite{LZCYW2026}, which we call the $SO(4)$ exclusion process. In this process, particles of two colours exchange, and pairs of particles of one colour with opposite charges convert into pairs of the other colour. The $SO(4)$ exclusion process is integrable, and its discrete-time dynamics can be constructed using Ref.~\cite{Vanicat2018}. We find the MPO between the out-of-equilibrium circuit and an equilibrium circuit. Lastly, we consider the stochastic six-vertex model~\cite{GwaSpohn1992,BCG2016} at its symmetric point with two boundary reservoirs, and construct its MPO intertwiner. 

The paper is organised as follows. In Sec.~\ref{sec:framework}, we formulate the zipper relations for circuits and show that they imply an intertwining relation both for brickwork circuits and for the ordered sequential update. In Sec.~\ref{sec:model}, we introduce the $SO(4)$ exclusion process and its circuit and construct the intertwiner. In Sec.~\ref{sec:vertex}, we consider the stochastic six-vertex model with two reservoirs, and construct its intertwiner at the symmetric point.

\section{MPO intertwiners for circuits}
\label{sec:framework}
We consider a one-dimensional lattice of $N$ sites, coupled to reservoirs at its two ends, where each site $i$ can be in one of $d$ states $\tau_i$. A probability distribution on the lattice is a vector $|P\rangle$ in the $N$-fold tensor product $(\mathbb C^d)^{\otimes N}$. In continuous time, it evolves according to $d|P\rangle/dt=H|P\rangle$, with a stochastic Hamiltonian of the form
\begin{equation}
H\defeq A_\text{L}+\sum_{i=1}^{N-1}h_{i,i+1}+A_\text{R},
\label{eq:Hgen}
\end{equation}
where $h_{i,i+1}$ acts on sites $i$ and $i+1$, and $A_\text{L}$ ($A_\text{R}$) describes the coupling to the left (right) reservoir on site 1 ($N$). In a stochastic circuit, the dynamics is updated in discrete steps, $|P(t+1)\rangle=\W|P(t)\rangle$, where $\W$ is a product of local stochastic gates, i.e., of matrices with non-negative entries whose columns sum to one. These are two-site gates $\W_{i,i+1}$, acting on sites $i$ and $i+1$, and reservoir gates $\W_\text{L}$ ($\W_\text{R}$), acting on site 1 ($N$). Given two circuits $\W$ and $\Wt$, built in the same order from the gates $\W_{i,i+1},\W_\text{L},\W_\text{R}$ and $\Wt_{i,i+1},\Wt_\text{L},\Wt_\text{R}$, we say that they are dual if there exists an intertwiner $\G$ such that
\begin{equation}
\W\,\G=\G\,\Wt .
\label{eq:intertwine}
\end{equation}

In continuous time, the corresponding relation $H\G=\G\tilde H$ between two Hamiltonians of the form Eq.~\eqref{eq:Hgen} was established in Ref.~\cite{FdGLV2026} for an MPO
\begin{equation}
\G\defeq \sum_{\tau,\tau'}\langle w|\bL^{\tau_1\tau'_1}\cdots\bL^{\tau_N\tau'_N}|v\rangle\,|\tau_1\dots\tau_N\rangle\langle\tau'_1\dots\tau'_N| .
\label{eq:MPOgen}
\end{equation}
Here $\bL$ is a rank-four tensor, whose entries $\bL^{\tau\tau'}$ act on an auxiliary space, and $\langle w|$ and $|v\rangle$ are boundary vectors in that space. We write Eq.~\eqref{eq:MPOgen} as $\G=\langle w|\bL_1\bL_2\cdots\bL_N|v\rangle$, where the subscript labels the site. Each local term of $H$ is mapped to the corresponding term of $\tilde H$ up to a local divergence. Summed over the bulk, these divergences telescope, and the two terms that remain at the ends of the chain are cancelled by the reservoir terms.

\begin{figure*}[t]
\centering
\includegraphics{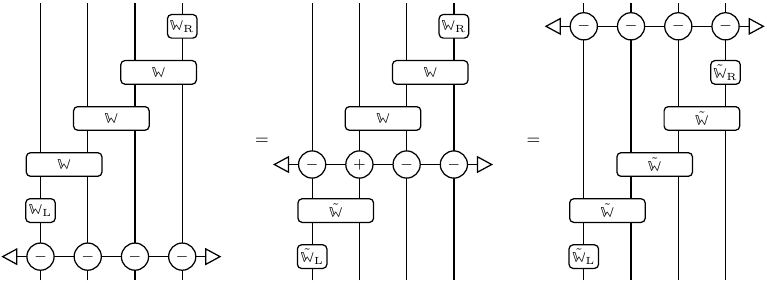}
\caption{One time step of the ordered sequential update, Eq.~\eqref{eq:seq}, acting on the MPO $\mathcal G^\text{seq}$ with the uniform shift $-x$, shown for $N=4$.}
\label{fig:seq}
\end{figure*}

\subsection{Brickwork Circuits}
\label{sec:brickwork}

In a brickwork circuit, one time step consists of two layers of gates,
\begin{equation}
\W\defeq \We\,\Wo .
\label{eq:Tdef}
\end{equation}
For odd $N$, the two layers are
\begin{equation}
\begin{gathered}
\Wo\defeq \W_\text{R}\prod_{j=1}^{(N-1)/2}\W_{2j-1,2j},\\
\We\defeq \W_\text{L}\prod_{j=1}^{(N-1)/2}\W_{2j,2j+1}.
\end{gathered}
\label{eq:layers}
\end{equation}
And for even $N$, $\Wo\defeq\prod_{j=1}^{N/2}\W_{2j-1,2j}$ and $\We\defeq\W_\text{L}\W_\text{R}\prod_{j=1}^{N/2-1}\W_{2j,2j+1}$. We consider the following MPO intertwiner whose tensors depend on a shift $x$ and alternate between the shifts $\pm x$ along the chain,
\begin{equation}
\G_\pm\defeq \langle w|\,\bL_1(\pm x)\,\bL_2(\mp x)\,\bL_3(\pm x)\cdots|v\rangle .
\label{eq:MPO}
\end{equation}
In the bulk, we impose the following relation, which we refer to as the exchange of shifts,
\begin{equation}
\W_{i,i+1}\,\bL_i(x)\bL_{i+1}(-x)=\bL_i(-x)\bL_{i+1}(x)\,\Wt_{i,i+1},
\label{eq:exchange}
\end{equation}
together with the boundary relations
\begin{equation}
\begin{gathered}
\langle w|\,\W_\text{L}\,\bL(-x)=\langle w|\,\bL(x)\,\Wt_\text{L},\\
\W_\text{R}\,\bL(x)|v\rangle=\bL(-x)|v\rangle\,\Wt_\text{R},
\end{gathered}
\label{eq:boundary}
\end{equation}
see Fig.~\ref{fig:local}. Unlike a local term in continuous time, the gate $\W_{i,i+1}$ is mapped exactly to its dual counterpart $\Wt_{i,i+1}$, without a divergence. Instead, the two shifts are exchanged. At the boundaries, the reservoir gates convert one shift into the other.

To see that these relations imply the intertwining relation, Eq.~\eqref{eq:intertwine}, let us consider first $\Wo\G_+$. Each bulk gate of $\Wo$ acts on $\bL_{2j-1}(x)\bL_{2j}(-x)$ and pulls through the MPO as $\Wt_{2j-1,2j}$, while exchanging the two shifts. For odd $N$, the gate $\W_\text{R}$ acts on $\bL_N(x)|v\rangle$ and turns it into $\bL_N(-x)|v\rangle$ by Eq.~\eqref{eq:boundary}. The original MPO is restored after pulling through the second layer, which gives us the duality relation, see Fig.~\ref{fig:brickwork},
\begin{equation}
\begin{aligned}
\Wo\,\G_+&=\G_-\,\Wt_\text{odd},\\
\We\,\G_-&=\G_+\,\Wt_\text{even},\\
\W\,\G_+&=\G_+\,\Wt .
\end{aligned}
\label{eq:duality}
\end{equation}

Finally, we relate these relations to continuous-time results of Ref.~\cite{FdGLV2026}. Suppose that the gates depend on a time step $\lambda$ as $\W_{i,i+1}=\id+\lambda h_{i,i+1}+O(\lambda^2)$ and $\W_\text{L,R}=\id+\lambda A_\text{L,R}+O(\lambda^2)$, and similarly for the dual gates, such that $\W=\id+\lambda H+O(\lambda^2)$ and $\Wt=\id+\lambda\tilde H+O(\lambda^2)$. For $\bL(x)=\bL+x\bZ+O(x^2)$ with $x=\lambda/2$ to the first order in $\lambda$, Eq.~\eqref{eq:exchange} reduces to the continuous-time relation of Ref.~\cite{FdGLV2026}. The exchange of shifts is therefore the finite-time-step form of the telescoping mechanism, $\bL_i(-x)\bL_{i+1}(x)-\bL_i(x)\bL_{i+1}(-x)=\lambda(\bL_i\bZ_{i+1}-\bZ_i\bL_{i+1})+O(\lambda^2)$.

\subsection{Sequential Circuits}
\label{sec:sequential}

The relations Eqs.~\eqref{eq:exchange} and~\eqref{eq:boundary} do not rely on the brickwork order. As a second example, consider the ordered sequential update from left to right~\cite{RSS1996,RSSS1998}, 
\begin{equation}
\W^\text{seq}\defeq \W_\text{R}\,\W_{N-1,N}\cdots\W_{1,2}\,\W_\text{L}.
\label{eq:seq}
\end{equation}
The MPO intertwiner is
\begin{equation}
    \G^\text{seq}\defeq \langle w|\bL_1(-x)\cdots\bL_N(-x)|v\rangle,
\end{equation}
which carries the same shift $-x$ on every site. The gate $\W_\text{L}$ acts first and turns the tensor on site 1 into $\bL_1(x)$ by Eq.~\eqref{eq:boundary}. The gate $\W_{1,2}$ then acts on $\bL_1(x)\bL_2(-x)$ and moves the shift $x$ to site 2, and each subsequent bulk gate moves it one site further to the right by Eq.~\eqref{eq:exchange}. Finally, $\W_\text{R}$ turns $\bL_N(x)$ back into $\bL_N(-x)$. Every gate thus pulls through the MPO as its dual counterpart as in the zipper of Ref.~\cite{HaegemanVerstraete2017}, see Fig.~\ref{fig:seq}. Hence
\begin{equation}
\W^\text{seq}\,\G^\text{seq}=\G^\text{seq}\,\Wt^\text{seq},
\label{eq:seqduality}
\end{equation}
where $\Wt^\text{seq}$ is the ordered sequential update built from the dual gates. In contrast to $\G_\pm$, the intertwiner $\G^\text{seq}$ has the same tensor on every site. For the reverse order, from right to left, the same holds with the uniform shift $+x$. 

\section{\texorpdfstring{$SO(4)$}{SO(4)} exclusion process}
\label{sec:model}

In the following, we construct the MPO intertwiner for the $SO(4)$ exclusion process, the four-species exclusion process associated with the $D_2\cong\mathfrak{so}(4)$ algebra~\cite{LZCYW2026}. We first define the process in continuous time and show that it decomposes into two SSEPs. Next, we introduce its integrable circuit and construct the intertwiner.

\subsection{The Process}
\label{sec:process}
\begin{figure}[t]
\centering
\includegraphics[width=0.95\columnwidth]{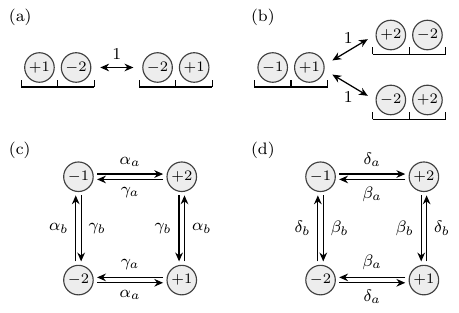}
\caption{Stochastic rules of the $SO(4)$ exclusion process. Grey circles denote particles, labelled by their species. (a), (b) Two examples of the bulk moves on two neighbouring sites, each with rate 1: (a) particles of different colours exchange, and (b) a same-colour pair with opposite charges converts into either ordered pair of the other colour. (c), (d) The reservoir moves on site 1 and on site $N$, respectively.}
\label{fig:species}
\end{figure}

Each site of the lattice carries exactly one particle, of species $\tau_i\in\{-2,-1,+1,+2\}$. We refer to $|\tau_i|$ as the colour of a particle and to the sign of $\tau_i$ as its charge, so that species $\pm1$ have one colour and species $\pm2$ the other. The stochastic Hamiltonian has the form Eq.~\eqref{eq:Hgen}, and its moves are listed in Table~\ref{tab:rules} and shown in Fig.~\ref{fig:species}. The bulk term $h_{i,i+1}$ consists of the following moves, each with rate 1. Two particles of different colours exchange their positions, $(\mu,\nu)\to(\nu,\mu)$ for $|\mu|\neq|\nu|$. Two particles of the same colour and opposite charges convert into either ordered pair of opposite charges of the other colour, $(\mu,-\mu)\to(\nu,-\nu)$ for $|\nu|\neq|\mu|$, where $\nu$ takes both signs, e.g., $(-1,+1)$ becomes $(+2,-2)$ or $(-2,+2)$. Two particles of the same species do not move. The boundary terms $A_\text{L}$ and $A_\text{R}$ change the species of the particle on the first and on the last site with the rates of Table~\ref{tab:rules}. The process thus has eight boundary parameters, $\{\alpha_\ell,\beta_\ell,\gamma_\ell,\delta_\ell\}_{\ell=a,b}$, where the meaning of the subscripts becomes clear below.

\begin{table}[t]
\caption{Stochastic rules of the $SO(4)$ exclusion process in continuous time. Bulk moves act on two neighbouring sites $(i,i+1)$, and reservoir moves on site 1 or $N$.}
\label{tab:rules}
\begin{ruledtabular}
\begin{tabular}{@{}llc@{}}
 & Transition & Rate\\
\colrule
Bulk & $(\mu,\nu)\to(\nu,\mu)$, \ $|\mu|\neq|\nu|$ & $1$\\
Bulk & $(\mu,-\mu)\to(\nu,-\nu)$, \ $|\nu|\neq|\mu|$ & $1$\\
Reservoir, & $-2\to+1$, \ $-1\to+2$ & $\alpha_a$\\
Site 1 & $+1\to-2$, \ $+2\to-1$ & $\gamma_a$\\
 & $-2\to-1$, \ $+1\to+2$ & $\alpha_b$\\
 & $-1\to-2$, \ $+2\to+1$ & $\gamma_b$\\
Reservoir, & same as on site 1 & $\alpha_\ell\to\delta_\ell$, $\gamma_\ell\to\beta_\ell$\\
Site $N$ & & \\
\end{tabular}
\end{ruledtabular}
\end{table}

\begin{figure}[t]
\centering
\includegraphics[width=0.7\columnwidth]{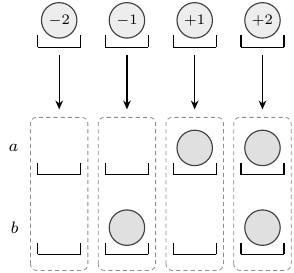}
\caption{Mapping of the four species onto two copies of SSEP, $a$ and $b$. Each species is represented by a pair of sites (dashed box), one in each copy, each of which is occupied or empty according to Eq.~\eqref{eq:bijection}.}
\label{fig:labels}
\end{figure}

The $SO(4)$ exclusion process decomposes into two independent copies of SSEP, labelled by $a$ and $b$~\cite{LZCYW2026}. To see this, we identify each species with a pair of occupations, see Fig.~\ref{fig:labels},
\begin{equation}
\begin{gathered}
-2\leftrightarrow(0,0),\qquad -1\leftrightarrow(0,1),\\
+1\leftrightarrow(1,0),\qquad +2\leftrightarrow(1,1).
\end{gathered}
\label{eq:bijection}
\end{equation}

\begin{figure}[t]
\centering
\includegraphics[width=0.95\columnwidth]{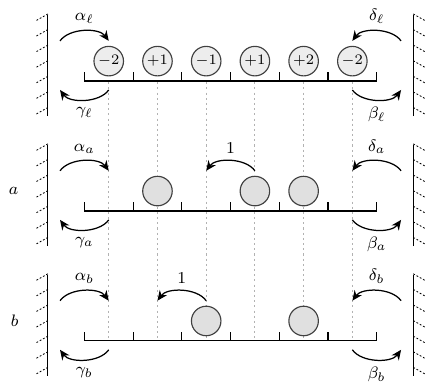}
\caption{A configuration of the $SO(4)$ exclusion process (top) and the same configuration as two decoupled copies of SSEP, $a$ and $b$, with their hopping and reservoir rates.}
\label{fig:lanes}
\end{figure}

Figure~\ref{fig:lanes} shows the dynamics in terms of two independent SSEPs with the state space $\mathcal H_a\otimes\mathcal H_b$ and $\mathcal H_\ell\defeq(\mathbb C^2_\ell)^{\otimes N}$. We use the SSEP terms of Ref.~\cite{FdGLV2026}, which read in the basis $(|0\rangle,|1\rangle)$ of one site
\begin{equation}
\begin{gathered}
h^\ell_{i,i+1}\defeq P^\ell_{i,i+1}-\id^\ell,\\
A^\ell_\text{L}\defeq \begin{pmatrix}-\alpha_\ell&\gamma_\ell\\\alpha_\ell&-\gamma_\ell\end{pmatrix},\qquad
A^\ell_\text{R}\defeq \begin{pmatrix}-\delta_\ell&\beta_\ell\\\delta_\ell&-\beta_\ell\end{pmatrix},
\end{gathered}
\label{eq:hA}
\end{equation}
where $P^\ell_{i,i+1}$ swaps sites $i$ and $i+1$. The local terms of the $SO(4)$ exclusion process are~\cite{LZCYW2026},
\begin{equation}
\begin{gathered}
h_{i,i+1}=h^a_{i,i+1}\otimes\id^b+\id^a\otimes h^b_{i,i+1},\\
A_\text{L,R}=A^a_\text{L,R}\otimes\id^b+\id^a\otimes A^b_\text{L,R},
\end{gathered}
\label{eq:localterms}
\end{equation}
which reproduce the transition rules of Table~\ref{tab:rules} and give
\begin{equation}
\begin{gathered}
H_{SO(4)}=H^a_\text{SSEP}\otimes\id^b+\id^a\otimes H^b_\text{SSEP},\\
H^\ell_\text{SSEP}\defeq A^\ell_\text{L}+\sum_{i=1}^{N-1}h^\ell_{i,i+1}+A^\ell_\text{R}.
\end{gathered}
\label{eq:H}
\end{equation}
The decomposition reflects the isomorphism $\mathfrak{so}(4)\cong\mathfrak{su}(2)\oplus\mathfrak{su}(2)$~\cite{LZCYW2026}. The four species span the vector representation of $\mathfrak{so}(4)$, which is the tensor product $\mathbb C^2_a\otimes\mathbb C^2_b$ of the spin-$\frac12$ representations of the two $\mathfrak{su}(2)$. Each SSEP bulk term is a ferromagnetic Heisenberg coupling and commutes with the total spin of its copy. Hence, the bulk is invariant under global $SO(4)$ transformations, and only the reservoirs break this symmetry. 

We assume that all rates are non-negative $\alpha_\ell,\beta_\ell,\gamma_\ell,\delta_\ell\ge0$, and that each reservoir has at least one non-zero rate, $\alpha_\ell+\gamma_\ell>0$ and $\beta_\ell+\delta_\ell>0$. The two reservoirs are thus characterised by their total rates, $\alpha_\ell+\gamma_\ell$ and $\beta_\ell+\delta_\ell$, which measure how fast a reservoir resets its boundary site, and by their densities
\begin{equation}
\rho^\ell_\text{L}\defeq\frac{\alpha_\ell}{\alpha_\ell+\gamma_\ell},\qquad \rho^\ell_\text{R}\defeq\frac{\delta_\ell}{\beta_\ell+\delta_\ell}.
\label{eq:densities}
\end{equation}
For each $\ell$, the reservoirs drive a current through the system when $\alpha_\ell\beta_\ell\neq\gamma_\ell\delta_\ell$, i.e., when $\rho^\ell_\text{L}\neq\rho^\ell_\text{R}$. We denote $H_{SO(4)}$ with such boundary rates by $H_\text{OE}$. We also define the equilibrium process $H_\text{E}$, which has the same bulk and the same right reservoirs $A^\ell_\text{R}$. And the left reservoirs $ r_\ell A^\ell_\text{R}$ with $r_\ell\defeq (\alpha_\ell+\gamma_\ell)/(\beta_\ell+\delta_\ell)$ have the densities of the right ones with unchanged total rates. Since both reservoirs have the same density, the steady state of $H_\text{E}$ is the Bernoulli state
\begin{equation}
|P^\text{ss}_\text{E}\rangle\defeq \bigotimes_{i=1}^N\big(|\pi^a\rangle\otimes|\pi^b\rangle\big),\qquad |\pi^\ell\rangle\defeq \begin{pmatrix}1-\rho^\ell_\text{R}\\\rho^\ell_\text{R}\end{pmatrix}.
\label{eq:bernoulli}
\end{equation}

\subsection{Stochastic Circuits}
\label{sec:circuit}
The integrable structure is studied in Li \textit{et al.}~\cite{LZCYW2026}. The $R$-matrix of the $SO(4)$ exclusion process is the $\mathfrak{so}(4)$ $R$-matrix in the vector representation, which is the tensor product of two SSEP $R$-matrices, and its $K$-matrices are tensor products of SSEP $K$-matrices. For a time step $\lambda>0$, the local SSEP gates are given by~\cite{Vanicat2018},
\begin{equation}
\begin{aligned}
\W_{i,i+1}&\defeq \W^a_{i,i+1}\otimes\W^b_{i,i+1},\\
\W_\text{L,R}&\defeq \W^a_\text{L,R}\otimes\W^b_\text{L,R}.
\end{aligned}
\label{eq:gateproduct}
\end{equation}
The bulk gate is
\begin{equation}
\W^\ell_{i,i+1}\defeq \frac{\id^\ell+\lambda P^\ell_{i,i+1}}{1+\lambda}\mathrel{=}\begin{pmatrix}1&0&0&0\\0&1-p&p&0\\0&p&1-p&0\\0&0&0&1\end{pmatrix},
\label{eq:bulkgate}
\end{equation}
in the basis $(|0\rangle,|1\rangle)$ of each site, where $p\defeq \lambda/(1+\lambda)$. The reservoir gates are
\begin{equation}
\begin{aligned}
\W^\ell_\text{L}&\defeq \id^\ell+\frac{2\lambda\,A^\ell_\text{L}}{2+\lambda(\alpha_\ell+\gamma_\ell)}\mathrel{=}\begin{pmatrix}1-\hat\alpha_\ell&\hat\gamma_\ell\\\hat\alpha_\ell&1-\hat\gamma_\ell\end{pmatrix},\\[4pt]
\W^\ell_\text{R}&\defeq \id^\ell+\frac{2\lambda\,A^\ell_\text{R}}{2+\lambda(\beta_\ell+\delta_\ell)}\mathrel{=}\begin{pmatrix}1-\hat\delta_\ell&\hat\beta_\ell\\\hat\delta_\ell&1-\hat\beta_\ell\end{pmatrix},
\end{aligned}
\label{eq:gates}
\end{equation}
where
\begin{equation}
\begin{gathered}
\hat\alpha_\ell\defeq \frac{2\lambda\alpha_\ell}{2+\lambda(\alpha_\ell+\gamma_\ell)},\qquad
\hat\gamma_\ell\defeq \frac{2\lambda\gamma_\ell}{2+\lambda(\alpha_\ell+\gamma_\ell)},\\[4pt]
\hat\delta_\ell\defeq \frac{2\lambda\delta_\ell}{2+\lambda(\beta_\ell+\delta_\ell)},\qquad
\hat\beta_\ell\defeq \frac{2\lambda\beta_\ell}{2+\lambda(\beta_\ell+\delta_\ell)}.
\end{gathered}
\label{eq:probs}
\end{equation}
The bulk gate is a stochastic matrix for every $\lambda>0$ and exchanges two neighbouring sites with probability $p$. On site 1 (site $N$), the reservoir gate fills an empty site with probability $\hat\alpha_\ell$ ($\hat\delta_\ell$) and empties an occupied one with probability $\hat\gamma_\ell$ ($\hat\beta_\ell$). Each reservoir rate is thus replaced by a transition probability per time step, and all gates are stochastic for $\lambda|\alpha_\ell-\gamma_\ell|\le2$ and $\lambda|\beta_\ell-\delta_\ell|\le2$. 

The $SO(4)$ gates are $\W=\W^a\otimes\W^b$, and the resulting rules for the species are listed in Table~\ref{tab:gates}. The equilibrium circuit $\Wt$ has the same bulk gates and the same right reservoir gate, and its left reservoir gate follows Table~\ref{tab:boundaries}, and is stochastic for $\lambda r_\ell|\beta_\ell-\delta_\ell|\le2$. We call it the equilibrium circuit because all its gates leave the Bernoulli state $|P^\text{ss}_\text{E}\rangle$ of Eq.~\eqref{eq:bernoulli} invariant. 

The continuous-time process is recovered as $\lambda\to0$. To first order in $\lambda$, the gates in Eqs.~\eqref{eq:bulkgate} and~\eqref{eq:gates} are $\id^\ell+\lambda h^\ell_{i,i+1}$ and $\id^\ell+\lambda A^\ell_\text{L,R}$, with the SSEP Hamiltonian. By Eqs.~\eqref{eq:localterms} and~\eqref{eq:gateproduct}, one time step is then $\W=\id+\lambda H_\text{OE}+O(\lambda^2)$, so that $t/\lambda$ time steps converge to the continuous-time evolution $e^{tH_\text{OE}}$ at fixed $t$, and likewise for $\Wt$ and $H_\text{E}$. The probability in Table~\ref{tab:gates} and the rate of Table~\ref{tab:rules} are related by $p=\lambda+O(\lambda^2)$.

\begin{table}[t]
\caption{Stochastic rules of the $SO(4)$ circuit, with $p$ and the reservoir probabilities given by Eqs.~\eqref{eq:bulkgate} and~\eqref{eq:probs}. }
\label{tab:gates}
\begin{ruledtabular}
\begin{tabular}{@{}llc@{}}
 & Transition & Probability\\
\colrule
Bulk & $(\mu,\nu)\to(\nu,\mu)$, $|\mu|\neq|\nu|$ & $p$\\
Bulk & $(\mu,-\mu)\to(-\mu,\mu)$ & $p^2$\\
Bulk & $(\mu,-\mu)\to(\nu,-\nu)$, $|\nu|\neq|\mu|$ & $p(1-p)$\\
Reservoir, & $-2\to+1$, $-1\to+2$ & $\hat\alpha_a(1\!-\!\hat\alpha_b)$, $\hat\alpha_a(1\!-\!\hat\gamma_b)$\\
Site 1 & $+1\to-2$, $+2\to-1$ & $\hat\gamma_a(1\!-\!\hat\alpha_b)$, $\hat\gamma_a(1\!-\!\hat\gamma_b)$\\
 & $-2\to-1$, $+1\to+2$ & $(1\!-\!\hat\alpha_a)\hat\alpha_b$, $(1\!-\!\hat\gamma_a)\hat\alpha_b$\\
 & $-1\to-2$, $+2\to+1$ & $(1\!-\!\hat\alpha_a)\hat\gamma_b$, $(1\!-\!\hat\gamma_a)\hat\gamma_b$\\
 & $-2\to+2$, $+2\to-2$ & $\hat\alpha_a\hat\alpha_b$, $\hat\gamma_a\hat\gamma_b$\\
 & $-1\to+1$, $+1\to-1$ & $\hat\alpha_a\hat\gamma_b$, $\hat\gamma_a\hat\alpha_b$\\
Reservoir, & same as on site 1 & $\hat\alpha_\ell\to\hat\delta_\ell$, $\hat\gamma_\ell\to\hat\beta_\ell$\\
Site $N$ & & \\
\end{tabular}
\end{ruledtabular}
\end{table}

\begin{table*}[t]
\caption{Boundary parameters of the out-of-equilibrium and the equilibrium dynamics that are related by duality transformations. We drop the index $\ell$. The densities of the reservoirs are $\rho_\text{L}=\alpha/(\alpha+\gamma)$ and $\rho_\text{R}=\delta/(\beta+\delta)$. The duality changes only the density of the left reservoir, from $\rho_\text{L}$ to $\rho_\text{R}$, and leaves the total rates $\alpha+\gamma$ and $\beta+\delta$ unchanged. $r=(\alpha+\gamma)/(\beta+\delta)$ and $s=1/(\alpha+\gamma)+1/(\beta+\delta)$. At the excluded values of $s$, the out-of-equilibrium dynamics has Jordan blocks. }
\label{tab:boundaries}
\begin{ruledtabular}
\begin{tabular}{llll}
Dynamics & Out-of-Equilibrium & Equilibrium & Allowed Parameters\\
\colrule
Continuous-Time& \multirow{4}{*}{$(\rho_\text{L},\rho_\text{R})$, $\rho_\text{L}\neq\rho_\text{R}$} & \multirow{4}{*}{$(\rho_\text{R},\rho_\text{R})$} & $\alpha,\beta,\gamma,\delta\ge0$, $s\notin\{1,\dots,N-1\}$\\
Brickwork &  & & $\alpha,\beta,\gamma,\delta\ge0$, $\lambda|\alpha-\gamma|$, $\lambda|\beta-\delta|$, $\lambda r|\beta-\delta|\le2$, $s\notin\{1,\dots,N-1\}$\\
Sequential &  & & $\alpha,\beta,\gamma,\delta\ge0$, $\lambda|\alpha-\gamma|$, $\lambda|\beta-\delta|$, $\lambda r|\beta-\delta|\le2$, $s\notin\{1,\dots,N-1\}$\\
Stochastic Six-Vertex &  & & $\rho_\text{L},\rho_\text{R}\in[0,1]$, $s=2/\lambda\notin\{1,\dots,N-2\}$\\
\end{tabular}
\end{ruledtabular}
\end{table*}

\subsection{MPO Intertwiner}
\label{sec:mpo}

We take the tensors of the continuous-time intertwiner of Ref.~\cite{FdGLV2026},
\begin{equation}
\begin{gathered}
\bL^\ell\defeq L^\ell Y_\ell^{-1},\qquad L^\ell\defeq \begin{pmatrix}-F_\ell&E_\ell\\F_\ell&D_\ell\end{pmatrix},\\
\bZ^\ell\defeq \begin{pmatrix}0&-\id\\0&\id\end{pmatrix}Y_\ell^{-1},
\end{gathered}
\label{eq:LZ}
\end{equation}
where $\id$ in $\bZ^\ell$ is the identity on the auxiliary space, and the operators $F_\ell$, $E_\ell$ and $D_\ell$ act on the auxiliary space and satisfy the bulk and boundary algebra
\begin{equation}
\begin{gathered}
\relax[E_\ell,F_\ell]=F_\ell,\quad [D_\ell,F_\ell]=-F_\ell,\\
[D_\ell,E_\ell]=D_\ell+E_\ell,\\
\langle w_\ell|(\alpha_\ell E_\ell-\gamma_\ell D_\ell)=\langle w_\ell|,\\
(\beta_\ell D_\ell-\delta_\ell E_\ell)|v_\ell\rangle=|v_\ell\rangle,
\end{gathered}
\label{eq:algebra}
\end{equation}
and
\begin{equation}
Y_\ell\defeq \begin{pmatrix}-\frac{1}{\alpha_\ell+\gamma_\ell}&1-\rho^\ell_\text{R}\\[2pt]\frac{1}{\alpha_\ell+\gamma_\ell}&\rho^\ell_\text{R}\end{pmatrix}.
\label{eq:Ya}
\end{equation}

We use the bidiagonal representation of the algebra Eq.~\eqref{eq:algebra} found in Ref.~\cite{FdGLV2026}, on an auxiliary space with the orthonormal basis $\{|m\rangle\}_{m\in\mathbb Z}$. Dropping the index $\ell$, its non-vanishing matrix elements are $D_{m,m}=-E_{m,m}=m+1/(\beta+\delta)$, $F_{m,m+1}=1/\eta_m$, $D_{m+1,m}=\delta(\alpha+\gamma)\,\eta_m/(\beta+\delta)$ and $E_{m+1,m}=\beta(\alpha+\gamma)\,\eta_m/(\beta+\delta)$, with $\eta_m\defeq (\beta+\delta)\big[m+1/(\alpha+\gamma)+1/(\beta+\delta)\big]/(\alpha\beta-\gamma\delta)$, and the boundary vectors are $\langle w_\ell|\defeq \sum_m\langle m|$ and $|v_\ell\rangle\defeq |0\rangle$. The operators $D_\ell$ and $E_\ell$ either keep $m$ or raise it by one, $F_\ell$ lowers it by one, and the entries of $\bZ^\ell$ leave it unchanged. Starting from $|v_\ell\rangle$, a product of $N$ tensors therefore only reaches the states with $|m|\le N$, so that the MPO is exact with bond dimension at most $2N+1$ on $N$ sites. 

In addition, the out-of-equilibrium dynamics has Jordan blocks at the fine-tuned rates $s_\ell\in\{1,\dots,N-1\}$, where $s_\ell\defeq 1/(\alpha_\ell+\gamma_\ell)+1/(\beta_\ell+\delta_\ell)$, at which the intertwiner does not apply. For $s_\ell=N$, some entries of the intertwiner diverge, but the intertwiner can be normalised by multiplying from the right with a matrix that commutes with the equilibrium dynamics and cancels the divergence. One possibility is $\mathcal N_\text{E}$ defined in Eq.~\eqref{eq:GpG}.

For the $SO(4)$ circuit, the tensor with a shift $x$ is
\begin{equation}
\bL(x)\defeq \bL^a(x)\otimes\bL^b(x),\qquad \bL^\ell(x)\defeq \bL^\ell+x\bZ^\ell,
\label{eq:quadratic}
\end{equation}
where $\otimes$ acts both on the physical spaces $\mathbb C^2_a\otimes\mathbb C^2_b$ and on the two auxiliary spaces, and the boundary vectors are $\langle w|\defeq \langle w_a|\otimes\langle w_b|$ and $|v\rangle\defeq |v_a\rangle\otimes|v_b\rangle$. And the MPO intertwiner $\G_\pm=\G^a_\pm\otimes\G^b_\pm$ has a bond dimension bounded by $(2N+1)^2$.

For any two shifts $x$ and $y$ and every time step $\lambda$,
\begin{multline}
(1+\lambda)\big[\W^\ell_{i,i+1}\bL^\ell_i(x)\bL^\ell_{i+1}(y)-\bL^\ell_i(y)\bL^\ell_{i+1}(x)\W^\ell_{i,i+1}\big]\\
=(\lambda-x+y)\big(\bL^\ell_i\bZ^\ell_{i+1}-\bZ^\ell_i\bL^\ell_{i+1}\big).
\label{eq:mismatch}
\end{multline}
A gate therefore exchanges two shifts if the shift on site $i$ exceeds that on site $i+1$ by its time step, $x-y=\lambda$. In particular, the exchange of shifts, Eq.~\eqref{eq:exchange}, with $\Wt^\ell_{i,i+1}=\W^\ell_{i,i+1}$, holds if and only if $x=\lambda/2$. For $x=\lambda/2$, the boundary algebra likewise implies the boundary relations, Eq.~\eqref{eq:boundary}, with the equilibrium reservoir gates $\Wt^\ell_\text{L,R}$. The shift is fixed by the time step, just like the integrable construction of discrete-time dynamics in Ref.~\cite{Vanicat2018}. 
Overall, with $x=\lambda/2$, we have the duality relation
\begin{equation}
\W\,\G_+=\G_+\,\Wt .
\label{eq:dualityD2}
\end{equation}

Furthermore, the duality transformation is invertible. The reverse duality
\begin{equation}
\Wt\,\G'_+=\G'_+\,\W
\label{eq:reverse}
\end{equation}
is given by an MPO of the same form, with the same staggering,
\begin{equation}
\begin{gathered}
\G'_+\defeq \langle w|\,\bL'_1(\tfrac\lambda2)\,\bL'_2(-\tfrac\lambda2)\,\bL'_3(\tfrac\lambda2)\cdots|v\rangle,\\
\bL'^\ell(x)\defeq Y_\ell\begin{pmatrix}D'_\ell-x&-E'_\ell-x\\F'_\ell&F'_\ell\end{pmatrix},
\end{gathered}
\label{eq:reverseMPO}
\end{equation}
where $\bL'(x)\defeq\bL'^a(x)\otimes\bL'^b(x)$, and $D'_\ell$, $E'_\ell$ and $F'_\ell$ follow from $D_\ell$, $E_\ell$ and $F_\ell$ by replacing $(\alpha_\ell,\beta_\ell,\gamma_\ell,\delta_\ell)\to(-\alpha_\ell,-\beta_\ell,-\gamma_\ell,-\delta_\ell)$, while $Y_\ell$ of Eq.~\eqref{eq:Ya} keeps the original rates. The two MPOs are inverse to each other up to a charge of $H_\text{E}$. For generic parameters,
\begin{equation}
\G_+^{-1}=\mathcal N_\text{E}\,\G'_+ ,\qquad \G'^{-1}_+=\G_+\,\mathcal N_\text{E},
\label{eq:inverse}
\end{equation}
where the charge $\mathcal N_\text{E}\defeq\mathcal N^a_\text{E}\otimes\mathcal N^b_\text{E}$ is given by 
\begin{equation}
\begin{gathered}
\mathcal N^\ell_\text{E}\defeq \langle 0|\,\mathbf Q^\ell_1\,\mathbf Q^\ell_2\cdots\mathbf Q^\ell_N|u_\ell\rangle,\\
\mathbf Q^\ell\defeq \frac{1}{\alpha_\ell+\gamma_\ell}\begin{pmatrix}\id&2|\pi^\ell\rangle\langle+|-\id\\0&\id\end{pmatrix},
\end{gathered}
\label{eq:GpG}
\end{equation}
$\langle+|\defeq (1,1)$, and $|u_\ell\rangle\defeq|0\rangle+|1\rangle/s_\ell$. The duality transformations form a closed MPO algebra. For a fixed time step $\lambda$ and fixed total rates $\alpha_\ell+\gamma_\ell$ and $\beta_\ell+\delta_\ell$, we define $\boldsymbol\rho\defeq(\rho^a_\text{L},\rho^a_\text{R},\rho^b_\text{L},\rho^b_\text{R})$ and $\mathcal Y\defeq\bigotimes_{i=1}^N(Y_a\otimes Y_b)_i$. The MPO
\begin{equation}
\G(\boldsymbol\rho,\boldsymbol\rho')\defeq\G_+(\boldsymbol\rho)\,\mathcal Y(\boldsymbol\rho)\mathcal Y(\boldsymbol\rho')^{-1}\,\G_+(\boldsymbol\rho')^{-1}
\label{eq:Gtilde}
\end{equation}
satisfies the following algebra for changing the generic out-of-equilibrium densities,
\begin{equation}
\begin{aligned}
\W(\boldsymbol\rho)\,\G(\boldsymbol\rho,\boldsymbol\rho')&=\G(\boldsymbol\rho,\boldsymbol\rho')\,\W(\boldsymbol\rho'),\\
\G(\boldsymbol\rho,\boldsymbol\rho')\,\G(\boldsymbol\rho',\boldsymbol\rho'')&=\G(\boldsymbol\rho,\boldsymbol\rho''),
\end{aligned}
\label{eq:closed}
\end{equation}
with bond dimension at most $4(2N+1)^4$ due to two copies of SSEP.

Up to normalisation, the steady state of the brickwork circuit is therefore $\G_+|P^\text{ss}_\text{E}\rangle$, and that of the sequential update is $\G^\text{seq}|P^\text{ss}_\text{E}\rangle$. They are given by the rank-three tensor $\mathbf M^\ell(x)\defeq\bL^\ell(x)|\pi^\ell\rangle=(E_\ell-x,\,D_\ell+x)^T$,
\begin{equation}
\begin{aligned}
\G_+|P^\text{ss}_\text{E}\rangle&=\bigotimes_{\ell=a,b}\langle w_\ell|\mathbf M^\ell_1(\tfrac\lambda2)\mathbf M^\ell_2(-\tfrac\lambda2)\cdots|v_\ell\rangle,\\
\G^\text{seq}|P^\text{ss}_\text{E}\rangle&=\bigotimes_{\ell=a,b}\langle w_\ell|\mathbf M^\ell_1(-\tfrac\lambda2)\mathbf M^\ell_2(-\tfrac\lambda2)\cdots|v_\ell\rangle.
\end{aligned}
\label{eq:MPS}
\end{equation}

\section{Stochastic six-vertex model}
\label{sec:vertex}
We now turn to another kind of discrete-time dynamics. We consider the transfer matrix of stochastic vertex models on the square lattice~\cite{GwaSpohn1992,BCG2016,Yang2024}, for example, studied in Gwa and Spohn~\cite{GwaSpohn1992} and couple it to two reservoirs.

\subsection{Gwa--Spohn at the Symmetric Point}
\label{sec:sixvertex}

\begin{figure}[t]
\centering
\includegraphics{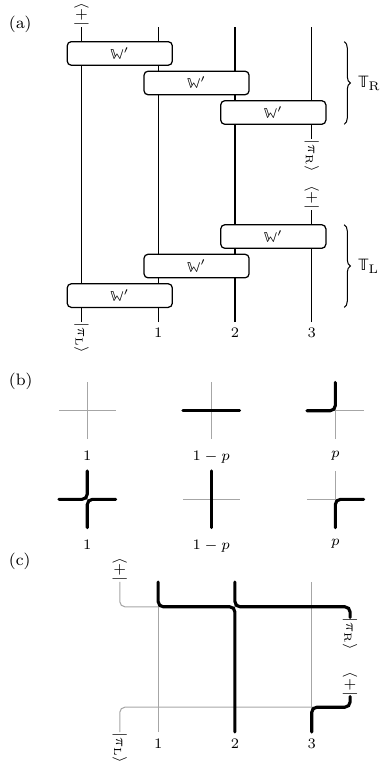}
\caption{(a) Gwa--Spohn setup as a circuit. One time step $\mathbb W^\text{S6V}=\Sw_\text{R}\Sw_\text{L}$ for $N=3$. Time runs upwards, and the leftmost line is site 0. The boundary states $|\pi_\text{L}\rangle$ and $|\pi_\text{R}\rangle$ prepare a site, and $\langle+|$ sums over a site. (b) Vertex weights of the stochastic six-vertex model at the symmetric point. (c) Illustration of a single time step as a configuration of the stochastic six-vertex model for $N=3$. Thick lines are paths, i.e., occupied edges, and thin lines are empty edges.}
\label{fig:sixvertex}
\end{figure}

We consider a single copy of SSEP, and the circuit is built from the bulk gate of SSEP followed by a swap of the two sites,
\begin{equation}
\begin{aligned}
\W'_{i,i+1}&\defeq P_{i,i+1}\W_{i,i+1}=\frac{\lambda\id+P_{i,i+1}}{1+\lambda}\\
&\mathrel{=}\begin{pmatrix}1&0&0&0\\0&p&1-p&0\\0&1-p&p&0\\0&0&0&1\end{pmatrix},
\end{aligned}
\label{eq:Wprime}
\end{equation}
which exchanges two neighbouring sites with probability $1-p$, and from two reservoirs with the densities $\rho_\text{L}$ and $\rho_\text{R}$. The boundary states are $|\pi_\text{L,R}\rangle\defeq (1-\rho_\text{L,R},\rho_\text{L,R})^T$. One time step consists of two layers of gates, see Fig.~\ref{fig:sixvertex}(a),
\begin{equation}
\begin{gathered}
\W^\text{S6V}\defeq \Sw_\text{R}\Sw_\text{L},\\
\Sw_\text{L}\defeq \langle+|_N\,\W'_{N-1,N}\cdots\W'_{1,2}\W'_{0,1}\,|\pi_\text{L}\rangle_0,\\
\Sw_\text{R}\defeq \langle+|_0\,\W'_{0,1}\cdots\W'_{N-2,N-1}\W'_{N-1,N}\,|\pi_\text{R}\rangle_N .
\end{gathered}
\label{eq:sweep}
\end{equation}
For $\Sw_\text{L}$, the left reservoir state is prepared at an additional site 0, the gates act from left to right as in the sequential update, and site $N$ is summed over, so that $\Sw_\text{L}$ maps the sites $1,\dots,N$ to $0,\dots,N-1$. The layer $\Sw_\text{R}$ acts in the same way from right to left and maps the sites back. The equilibrium circuit is $\Wt^\text{S6V}\defeq \Sw_\text{R}\Swt_\text{L}$ with $\Swt_\text{L}\defeq \langle+|_N\,\W'_{N-1,N}\cdots\W'_{0,1}\,|\pi_\text{R}\rangle_0$, i.e., the left boundary state becomes the right boundary state, see Table~\ref{tab:boundaries}. 

\begin{figure*}[t]
\centering
\includegraphics[scale=0.95]{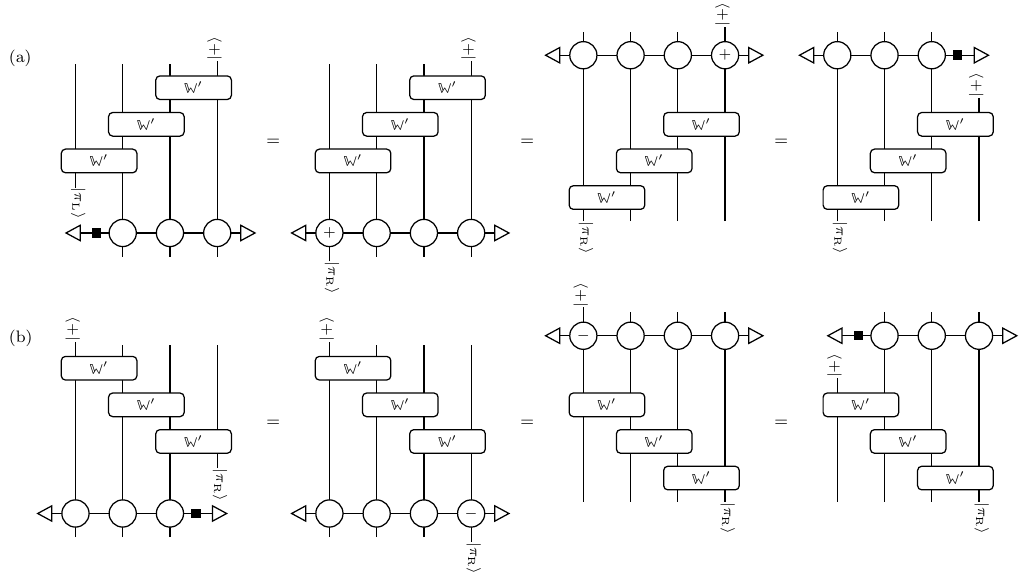}
\caption{The two layers acting on the MPOs $\mathcal G_\text{L}$ and $\mathcal G_\text{R}$ for $N=3$. Empty circles are the tensors $\mathbf L(c)$, circles labelled $\pm$ are $\mathbf L(c_\pm)$, and black squares are the operator $C$. (a) From $\Sw_\text{L}\mathcal G_\text{L}$ to $\mathcal G_\text{R}\Swt_\text{L}$. (b) From $\Sw_\text{R}\mathcal G_\text{R}$ to $\mathcal G_\text{L}\Sw_\text{R}$.}
\label{fig:sweep}
\end{figure*}

The circuit $\W^\text{S6V}$ is the stochastic six-vertex model~\cite{GwaSpohn1992,BCG2016} at its symmetric point on a strip of $N$ columns, see Fig.~\ref{fig:sixvertex}(c). Its configurations are paths that do not share edges, and each row is one layer. The vertical edges between two rows carry the configuration of the particles, and the horizontal edges carry the particles that move along the row. At each vertex, a single path continues straight with probability $1-p$ and turns with probability $p$. And two paths that meet at a vertex both turn, see Fig.~\ref{fig:sixvertex}(b). At the symmetric point, horizontal and vertical paths turn with the same probability. In the basis where $|1\rangle$ denotes an edge carrying a path and $|0\rangle$ an empty edge, each vertex is therefore the bulk gate $\W_{i,i+1}$ of Eq.~\eqref{eq:bulkgate}.

\subsection{MPO Intertwiner}
\label{sec:gwaspohn}
The MPO intertwiner is defined by the algebra Eq.~\eqref{eq:algebra}. We consider the boundary states with $\rho_\text{L}\neq\rho_\text{R}$. Since the layers shift the sites, we consider two MPOs,
\begin{equation}
\begin{gathered}
\G_\text{L}\defeq \langle w|C\,\bL_1(c)\cdots\bL_N(c)|v\rangle,\\
\G_\text{R}\defeq \langle w|\bL_0(c)\cdots\bL_{N-1}(c)\,C|v\rangle,
\end{gathered}
\label{eq:GLR}
\end{equation}
on the sites $1,\dots,N$ and $0,\dots,N-1$ with a shift $c$ and the operator $C\defeq E+D$.

Since $P_{i,i+1}^2=\id$, the gate $\W'_{i,i+1}=(\id+P_{i,i+1}/\lambda)/(1+1/\lambda)$ is the bulk gate of Eq.~\eqref{eq:bulkgate} with $\lambda$ replaced by $1/\lambda$. By Eq.~\eqref{eq:mismatch}, it therefore exchanges two shifts if the left one exceeds the right one by $1/\lambda$. A tensor with the shift $c_+$ therefore moves to the right and one with $c_-$ to the left through tensors with the shift $c$,
\begin{equation}
\begin{gathered}
\W'_{i,i+1}\,\bL_i(c_+)\bL_{i+1}(c)=\bL_i(c)\bL_{i+1}(c_+)\,\W'_{i,i+1},\\
\W'_{i,i+1}\,\bL_i(c)\bL_{i+1}(c_-)=\bL_i(c_-)\bL_{i+1}(c)\,\W'_{i,i+1},
\end{gathered}
\label{eq:exchange0}
\end{equation}
with $c_\pm\defeq c\pm1/\lambda$.

At the ends, the boundary states take over the role of the reservoir gates in Eq.~\eqref{eq:boundary}. We impose the following for the left end, 
\begin{equation}
\begin{gathered}
|\pi_\text{L}\rangle_0\,\langle w|C=\langle w|\bL_0(c_+)\,|\pi_\text{R}\rangle_0,\\
\langle+|_N\,\bL_N(c_+)|v\rangle=C|v\rangle\,\langle+|_N.
\end{gathered}
\label{eq:vectorsL}
\end{equation}
At the right end, we require the same with the shift $c_-$,
\begin{equation}
\begin{gathered}
|\pi_\text{R}\rangle_N\,C|v\rangle=\bL_N(c_-)|v\rangle\,|\pi_\text{R}\rangle_N,\\
\langle+|_0\,\langle w|\bL_0(c_-)=\langle w|C\,\langle+|_0 .
\end{gathered}
\label{eq:vectorsR}
\end{equation}
The second lines of Eqs.~\eqref{eq:vectorsL} and~\eqref{eq:vectorsR} hold for every shift, since $\langle+|\bL(y)=C\langle+|$. With $\bL(y)|\pi_\text{R}\rangle=\mathbf M(y)$, the first lines read $\langle w|(E-c_+,\,D+c_+)^T=\pi_\text{L}\,\langle w|C$ and $(E-c_-,\,D+c_-)^T|v\rangle=\pi_\text{R}\,C|v\rangle$, and the boundary relations of Eq.~\eqref{eq:algebra} are realised by $c_+=1/(\alpha+\gamma)$ and $c_-=-1/(\beta+\delta)$, i.e., 
\begin{equation}
\frac{1}{\alpha+\gamma}+\frac{1}{\beta+\delta}=\frac2\lambda,\qquad
c=\frac12\Big(\frac{1}{\alpha+\gamma}-\frac{1}{\beta+\delta}\Big).
\label{eq:pinned}
\end{equation}
Note that the circuit has three parameters, $\lambda$, $\rho_\text{L}$ and $\rho_\text{R}$, whereas the MPO intertwiner has five, the four rates and the shift $c$. The densities and Eq.~\eqref{eq:pinned} fix four of them. The MPO intertwiner has one free parameter, which is the split of $2/\lambda$ between $1/(\alpha+\gamma)$ and $1/(\beta+\delta)$, or equivalently the shift $c$. And we fix it by the symmetric choice $\alpha+\gamma=\beta+\delta=\lambda$ and $c=0$.

In addition, the intertwiner does not apply for $2/\lambda\in\{1,\dots,N-2\}$, where the out-of-equilibrium dynamics has Jordan blocks. For $2/\lambda=N-1$, some entries of the intertwiner diverge, but the intertwiner can be normalised in the same way with $\mathcal N^\text{S6V}_\text{E}$ defined in Eq.~\eqref{eq:GpG6V}.

With these relations, each layer pulls through the MPO using the generalised zipper condition. For $\Sw_\text{L}\G_\text{L}$, the left reservoir turns $C$ into $\bL_0(c_+)$, and the gates move this tensor to site $N$ by the first relation of Eq.~\eqref{eq:exchange0}, see Fig.~\ref{fig:sweep}(a). For $\Sw_\text{R}\G_\text{R}$, the same happens from right to left with $\bL_N(c_-)$, see Fig.~\ref{fig:sweep}(b). Thus, we have the dualities
\begin{equation}
\begin{aligned}
\Sw_\text{L}\,\G_\text{L}&=\G_\text{R}\,\Swt_\text{L},\\
\Sw_\text{R}\,\G_\text{R}&=\G_\text{L}\,\Sw_\text{R},\\
\W^\text{S6V}\,\G_\text{L}&=\G_\text{L}\,\Wt^\text{S6V}.
\end{aligned}
\label{eq:duality6V}
\end{equation}
The reverse duality $\Wt^\text{S6V}\G'_\text{L}=\G'_\text{L}\W^\text{S6V}$ is given by the MPO
\begin{equation}
\G'_\text{L}\defeq \langle w|F'\,\bL'_1(c)\cdots\bL'_N(c)|v\rangle,
\label{eq:reverse6V}
\end{equation}
with the tensor $\bL'(x)$ of Eq.~\eqref{eq:reverseMPO} and the same shift $c$, where the operator $F'$ takes the place of $C$. The two MPOs are inverse to each other up to a charge of $\Wt^\text{S6V}$. For generic parameters,
\begin{equation}
\G_\text{L}^{-1}=\mathcal N^\text{S6V}_\text{E}\,\G'_\text{L},\qquad \G'^{-1}_\text{L}=\G_\text{L}\,\mathcal N^\text{S6V}_\text{E},
\label{eq:inverse6V}
\end{equation}
where the charge is given by
\begin{equation}
\mathcal N^\text{S6V}_\text{E}\defeq\frac{1}{\alpha+\gamma}\langle+|\,\mathbf Q_1\mathbf Q_2\cdots\mathbf Q_N|u\rangle,
\label{eq:GpG6V}
\end{equation}
with $\mathbf Q$ and $|u\rangle$ of Eq.~\eqref{eq:GpG} at $s=2/\lambda$. The closed MPO algebra of Eqs.~\eqref{eq:Gtilde} and~\eqref{eq:closed} holds in the same form, with $\G_+$, $\W$ and $\boldsymbol\rho$ replaced by $\G_\text{L}$, $\W^\text{S6V}$ and $(\rho_\text{L},\rho_\text{R})$.

Lastly, the equilibrium circuit $\Wt^\text{S6V}$ leaves the Bernoulli state $|P^\text{ss}_\text{E}\rangle=|\pi_\text{R}\rangle^{\otimes N}$ invariant. By Eq.~\eqref{eq:duality6V}, the unnormalised steady state of $\W^\text{S6V}$ is
\begin{equation}
\G_\text{L}|P^\text{ss}_\text{E}\rangle=\langle w|C\,\mathbf M_1(c)\cdots\mathbf M_N(c)|v\rangle.
\label{eq:MPS6V}
\end{equation}

\section{Conclusion}
\label{sec:discussion}

In this work, we have extended MPO intertwiners of boundary-driven Markov processes from continuous time to stochastic circuits. For continuous-time dynamics, the intertwining relation follows from the telescoping of local divergences in a sum of local terms. For discrete-time dynamics, this role is taken over by a generalised zipper condition. We have applied this construction to the $SO(4)$ exclusion process with brickwork and sequential update, and to the stochastic six-vertex model at its symmetric point. In both cases, the generic out-of-equilibrium circuit is equivalent to an equilibrium one. For future work, we hope to extend our approach to matrix product density operators and to explore potential dualities in boundary-driven Lindbladians~\cite{Prosen2015}. 

\begin{acknowledgments}
We thank Rouven Frassek and Jan de Gier for collaboration on related work, and thank Cristian Giardinà for helpful discussions. JL and FV acknowledge support from the UKRI Grant No. EP/Z003342/1. We have used AI to assist in preparing the figures and improving the presentation of the manuscript.
\end{acknowledgments}
 
\bibliography{references}
\end{document}